\documentclass[twocolumn]{aastex702}
\hypersetup{linkcolor=blue,citecolor=blue,filecolor=cyan,urlcolor=magenta}
\usepackage[T1]{fontenc}

\usepackage{amsmath}  % align, \dfrac (Equation eq:margin)
\newcommand{\fdet}{f_{\rm det}}
\newcommand{\fdrop}{f_{\rm drop}}
\newcommand{\sdet}{e_{\rm det}}
\newcommand{\sdrop}{e_{\rm drop}}

\begin{document}

\shorttitle{Roman Breaker Monitor}
\title{Roman Breaker Monitor. Candidates of Lyman and Balmer break galaxies labeled by community and a classifier in the commissioning data of the Nancy Grace Roman Space Telescope}

\author[0000-0003-4442-2750,sname='Shimakawa']{Rhythm Shimakawa}
\affiliation{Waseda Institute for Advanced Study (WIAS), Waseda University, 1-21-1, Nishi-Waseda, Shinjuku, Tokyo, 169-0051, Japan}
\email[show]{rhythm.shimakawa@aoni.waseda.jp}  

\author[orcid=0009-0001-9170-3363,gname=Jialai, sname='Wang']{Jialai Wang} 
\affiliation{Department of Astronomy, University of Science and Technology of China, Hefei 230026, China}
\affiliation{Kavli Institute for the Physics and Mathematics of the Universe (WPI), The University of Tokyo Institutes for Advanced Study, The University of Tokyo, Kashiwa, Chiba 277-8583, Japan}
\email{jialaiwang@mail.ustc.edu.cn}

\author[orcid=0009-0005-1487-7772, gname=Ryo, sname=Sutanto]{Ryo Albert Sutanto}
\affiliation{Astronomical Institute, Tohoku University, 6-3 Aramaki, Aoba-ku, Sendai 980-8578, Japan}
\email{ryo.sutanto@astr.tohoku.ac.jp}

\author[orcid=0000-0002-8299-0006, gname=Naoki, sname=Matsumoto]{Naoki Matsumoto}
\affiliation{Astronomical Institute, Tohoku University, 6-3 Aramaki, Aoba-ku, Sendai 980-8578, Japan}
\email{naoki.matsumoto@astr.tohoku.ac.jp}

\author[orcid=0009-0009-8116-0316, gname=Kosuke, sname=Takahashi]{Kosuke Takahashi}
\affiliation{Astronomical Institute, Tohoku University, 6-3 Aramaki, Aoba-ku, Sendai 980-8578, Japan}
\email{kosuke.takahashi@astr.tohoku.ac.jp}

\author[orcid=0009-0006-1192-1624, gname=Riku, sname=Sato]{Riku A. Sato}
\affiliation{Department of Physics, School of Advanced Science and Engineering, Faculty of Science and Engineering, Waseda University, 3-4-1 Okubo, Shinjuku, Tokyo 169-8555, Japan}
\email{sato.riku2019@toki.waseda.jp}

\author[orcid=0009-0001-1257-1770, gname=Kun-Bao, sname=Yang]{Kun-Bao Yang}
\affiliation{Astronomical Institute, Tohoku University, 6-3 Aramaki, Aoba-ku, Sendai 980-8578, Japan}
\email{kbyang@astr.tohoku.ac.jp}

\author[orcid=0000-0002-2725-302X, gname=Yongming, sname=Liang]{Yongming Liang}
\affiliation{National Astronomical Observatory of Japan, 2-21-1 Osawa, Mitaka, Tokyo 181-8588, Japan}
\email{yongming.liang@nao.ac.jp}

\author[orcid=0000-0003-2984-6803, gname=Masafusa, sname=Onoue]{Masafusa Onoue}
\affiliation{Waseda Institute for Advanced Study (WIAS), Waseda University, 1-21-1, Nishi-Waseda, Shinjuku, Tokyo, 169-0051, Japan}
\affiliation{Kavli Institute for the Physics and Mathematics of the Universe (WPI), The University of Tokyo Institutes for Advanced Study, The University of Tokyo, Kashiwa, Chiba 277-8583, Japan}
\email{masafusa.onoue@aoni.waseda.jp}

\author[orcid=0000-0002-0267-9024,gname=Gareth, sname='Jones']{Gareth C. Jones}
\affiliation{Kavli Institute for Cosmology, University of Cambridge, Madingley Road, Cambridge CB3 0HA, UK}
\affiliation{Cavendish Laboratory, University of Cambridge, 19 JJ Thomson Avenue, Cambridge CB3 0HE, UK}
\email{gj283@cam.ac.uk}

\author[orcid=0000-0002-8512-1404, gname=Takahiro, sname=Morishita]{Takahiro Morishita}
\affiliation{Astronomical Institute, Tohoku University, 6-3 Aramaki, Aoba-ku, Sendai 980-8578, Japan}
\email{morishita@astr.tohoku.ac.jp}

\author[orcid=0000-0002-4377-903X, gname=Kohei, sname=Ichikawa]{Kohei Ichikawa}
\affiliation{Frontier Research Institute for Interdisciplinary Sciences, Tohoku University, Sendai, Miyagi 980-8578, Japan}
\affiliation{Astronomical Institute, Tohoku University, 6-3 Aramaki, Aoba-ku, Sendai 980-8578, Japan}
\email{k.ichikawa@astr.tohoku.ac.jp}

\author[orcid=0000-0002-7779-8677, gname=Akio, sname=Inoue]{Akio K. Inoue}
\affiliation{Waseda Research Institute for Science and Engineering, Faculty of Science and Engineering, Waseda University, 3-4-1 Okubo, Shinjuku, Tokyo 169-8555, Japan}
\affiliation{Department of Physics, School of Advanced Science and Engineering, Faculty of Science and Engineering, Waseda University, 3-4-1 Okubo, Shinjuku, Tokyo 169-8555, Japan}
\email{akinoue@aoni.waseda.jp}

\begin{abstract}

We introduce a public catalog of Lyman and Balmer break galaxy candidates and artifacts based on wide-field imaging data from the Nancy Grace Roman Space Telescope (NGRST).
Its key feature is that it is continuously updated on the open platform (termed ``Roman Breaker Monitor'') with new data and labels during the 5-year prime mission.
The platform processes Level 3 products to run photometry and extract Lyman and Balmer break galaxy candidates showing dropouts in the near-infrared filters. 
Any researcher with a valid ORCID can contribute to classification on the dedicated website.
After a one-week trial period following the public release of commissioning data on 2026 December 9, we established the initial catalog of 2,931 candidates over an effective area of $\sim 4.2$ deg$^2$.
We then refined the candidates to 1,466 sources using a gradient boosting classifier trained with the collected labels, where the current model excludes artifacts with an AUC of 0.997.
We also discuss how to conveniently remove artifacts from the Level 4 catalog based on the collected labels.
Our scheme is expected to provide ultimately provide of the order of $10^6$ refined candidates in the medium and deep tiers of the NGRST's High-Latitude Wide-Area Survey.

\end{abstract}



\section{Introduction}
\label{sec:intro}

% [P1: Scientific motivation,]
The Nancy Grace Roman Space Telescope (NGRST) opens a new regime for wide-field near-infrared extragalactic surveys \citep{Spergel2015,Akeson2019,Perkins2024}. 
Through its High-Latitude Wide-Area Survey \citep[HLWAS,][]{Roman2026}, the Wide Field Instrument (WFI; \citealt{Mosby2020,Schlieder2024}) combines space-based angular resolution with a field of view roughly two orders of magnitude larger than that of the James Webb Space Telescope (JWST), enabling statistical censuses of rare galaxy populations across cosmic time. 
Such rare populations include two key classes of break galaxies that trace distinct phases of galaxy evolution. 
Lyman-break galaxies (LBGs; \citealt{Guhathakurta1990,Steidel1992,Steidel1996,Steidel1999}) at $z\gtrsim8$ probe early star formation and the epoch of reionization \citep[][and references therein]{Adamo2025,Matthee2025,Smit2026,Bouwens2026}, while Balmer/4000\,\AA-break galaxies \citep{Bruzual1983,Balogh1999,Franx2003,vanDokkum2003} at $z\gtrsim2$ constrain the early assembly and quenching of massive stellar systems \citep[][and references therein]{Whitaker2026,Bluck2026a,Bluck2026b,Davies2026}. 

Remarkably, dropout color selections with NGRST can capture candidates from both populations within the same color space. 
Because separating these two regimes relies on subsequent spectral energy distribution (SED) fitting and photometric redshift (photo-$z$) estimation, both populations can be targeted uniformly at the initial selection stage, where removing instrumental artifacts is the shared first-order barrier. 
Indeed, even from the earliest NGRST observations, initial studies have already reported promising candidates in both classes, including quiescent galaxies \citep{Baker2026} and UV-luminous high-$z$ candidates \citep{Li2026,Kokorev2026,Liang2026,Turner2026,Harvey2026}.

% [P2: Practical gap in public NGRST data]
Despite these early demonstrations, turning public NGRST data products, especially from pre-release stages, into reliable, science-ready, survey-scale break-galaxy samples (hereafter breakers) remains challenging. 
Although public Level~3 mosaics and Level~4 source catalogs are released on a per-visit and per-filter basis, no public multi-band catalog currently exists. 
Simply applying standard color criteria established in recent deep surveys \citep{Hainline2020,Valentino2023,Hainline2024,Whitler2025} directly to naive cross-matches of public single-filter catalogs would produce candidates overwhelmingly dominated by artifacts rather than genuine sources.

% [P3: Visual inspection bottlenecks]
These issues are not unique to NGRST. 
In fact, explorations for break galaxies still rely heavily on visual inspection as the final selection step, most actively during the initial phase of a new survey when detector systematics and reduction pipelines are still maturing. 
The visual inspection is especially critical for LBGs at $z\gtrsim7$, as artifacts can easily outnumber them because of their low surface number densities. 
In high-redshift searches with JWST, visual inspection remains standard practice for rejecting diffraction spikes, detector-edge artifacts, hot pixels, and cross-talk, even after automated masking \citep{Finkelstein2023,Harikane2023,Morishita2023,Donnan2024,Whitler2025}. 
In wide-area surveys, the same challenge remains and scales with the survey volume, making it almost impossible to control the quality of samples against artifacts as shown in both ground-based near-infrared surveys \citep[e.g.,][]{Bowler2014} and early Euclid analyses \citep{Weaver2025,Varadaraj2026}. 
In a Lyman-break galaxy survey with Euclid and UltraVISTA by \citet{Varadaraj2026}, for example, visual inspection alone removed more than half of an initial candidate sample, reducing from 1,872 to 751 sources by eliminating diffraction spikes and cross-talk. 
Crucially, pre-launch forecasts typically model only astrophysical contaminants, such as intermediate-redshift galaxies and cool Galactic dwarfs \citep{vanMierlo2022,EuclidCollaboration2026}, and exclude instrumental artifacts even when noting potential effects like optical ghosts and persistence.

% [P4: Main argument]
At the scale of NGRST, ad hoc visual inspection performed by a small team after the fact is unsustainable. 
Rather than treating visual inspection as an unrecorded post-processing step, our main goal is to build the inspection systematically from the first available data so that labels are publicly shared, recorded, and converted directly into a trained classifier. 
Precedents for scaling human labels into automated classifiers include citizen-science galaxy morphology projects \citep{Dieleman2015,DominguezSanchez2018,Walmsley2022,Shimakawa2024}. 
For artifact rejection specifically, wide-field time-domain surveys such as the Palomar Transient Factory \citep[PTF,][]{Bloom2012,Brink2013} and the Zwicky Transient Facility \citep[ZTF,][]{Duev2019} provide a mature blueprint in which accumulated human labels train automated real-bogus classifiers. 
Unlike general public projects, however, distinguishing faint breaker candidates from subtle instrumental artifacts requires background knowledge of astronomical observations, detector behavior, and multi-band imaging; otherwise, the risk of misclassification would be high. 
Therefore, we implement a continuous monitoring loop during the 5-year prime mission of NGRST \citep{Perkins2024,Schlieder2024}. 
Here, public NGRST data on Amazon Web Services\footnote{\url{https://aws.amazon.com/}} (AWS) S3 are scanned weekly to extract candidates, which are then presented on a public web interface where ORCID-authenticated users assign standardized labels\footnote{\url{https://romanbreakers.org/}}.
These accumulated labels train an artifact-rejection classifier that delivers progressively cleaned samples as survey data are released.

% [P5: Timeline and deliverables]
In this paper, we establish this framework through a pilot run on the NGRST commissioning data in 2026 December, preceding routine production on survey data starting on 2027 January 1. 
Specifically, this work delivers (i)~the multi-band candidate extraction pipeline, (ii)~the labeled commissioning catalog released publicly on Zenodo, (iii)~an empirical artifact taxonomy and practical removal recipes, (iv)~the trained artifact-rejection classifier and its measured performance, (v)~the cleaned sample after artifact removal together with SEDs and photo-$z$ probability distribution functions (PDFs) for representative $F106$-dropout candidates, and (vi)~the production architecture for weekly survey monitoring.
We assume a flat $\Lambda$CDM cosmology with \(H_0 = 70\,\mathrm{km\,s^{-1}\,Mpc^{-1}}\), \(\Omega_{\rm m} = 0.3\), and \(\Omega_\Lambda = 0.7\). 
All magnitudes are quoted in the AB system \citep{Oke1983}.

%% ====================================================================================================
\section{Data} \label{sec:data}
\subsection{Roman Level 3 mosaics}

%% ---- Summary table of the data.
%% Filled 2026 Dec 16 from data/cache/area/field_summary.csv (skycells.csv + catalog frozen 2026 Dec 16).
\begin{deluxetable}{llrrrrrcccrr}
\tablecaption{Summary of the fields: position, area, 3-band depths and the number of candidates. \label{tab:summary}}
\tablehead{\colhead{Field} & \colhead{PID} & \colhead{R.A.} & \colhead{Decl.} & \colhead{$N_{\rm cell}$} & \colhead{$A_{\rm obs}$} & \colhead{$A_{\rm eff}$} & \multicolumn{3}{c}{$5\sigma$ depth (mag)} & \colhead{$N_{\rm cand}$} & \colhead{$N_{\rm br}$} \\
\colhead{} & \colhead{} & \colhead{(deg)} & \colhead{(deg)} & \colhead{} & \colhead{(deg$^2$)} & \colhead{(deg$^2$)} & \colhead{$F106$} & \colhead{$F129$} & \colhead{$F158$} & \colhead{} & \colhead{}}
\colnumbers
\startdata
PFAC  & 1084,1088 & 264.15 & $+73.16$ & 100 & 0.496 & 0.333 & 26.72 & 26.90 & 27.17 & 877 & 362 \\
EDF-S & 1062 & 58.84 & $-49.33$ & 163 & 0.694 & 0.492 & 26.50 & 26.47 & 26.41 & 1,051 & 569 \\
West of EDF-S & 1089 & 55.57 & $-47.35$ & 113 & 0.488 & 0.425 & 25.65 & 25.77 & 25.83 & 168 & 37 \\
Abell 3128 & 1061 & 52.52 & $-52.58$ & 4 & 0.023 & 0.021 & 26.47 & \nodata & 26.36 & 5 & 4 \\
\hline
\multicolumn{2}{l}{CAR-168: Backgrounds} & & & & & & & & & & \\
\quad 142p27 & 1020 & 140.84 & $+26.84$ & 92 & 0.398 & 0.379 & 26.08 & 26.02 & 26.02 & 73 & 45 \\
\quad 156p18, 156p21 & 1020 & 155.43 & $+19.30$ & 95 & 0.396 & 0.354 & 25.50 & 25.47 & 25.45 & 55 & 41 \\
\quad 156p09, 156p12 & 1020 & 156.49 & $+9.95$ & 98 & 0.397 & 0.355 & 25.34 & 25.32 & 25.29 & 80 & 49 \\
\quad 228p38, 228p42 & 1020 & 228.69 & $+39.68$ & 100 & 0.398 & 0.348 & 25.73 & 25.70 & 25.68 & 115 & 55 \\
\quad 228m03 & 1020 & 229.43 & $-3.63$ & 87 & 0.359 & 0.221 & 25.53 & 25.51 & 25.49 & 62 & 29 \\
\quad 239p06 & 1020 & 239.65 & $+6.17$ & 86 & 0.359 & 0.210 & 25.79 & 25.74 & 25.73 & 61 & 31 \\
\quad 248p76 & 1020 & 247.54 & $+74.94$ & 92 & 0.397 & 0.343 & 26.24 & 26.20 & 26.17 & 114 & 38 \\
\quad 305m31 & 1020 & 304.60 & $-29.86$ & 92 & 0.397 & 0.339 & 25.72 & 25.68 & 25.63 & 103 & 64 \\
\quad 336m09 & 1020 & 337.01 & $-8.49$ & 93 & 0.397 & 0.351 & 25.93 & 25.89 & 25.86 & 167 & 56 \\
\hline
Total & & & & 1,215 & 5.199 & 4.170 & & & & 2,931 & 1,380 \\
\enddata
\tablecomments{Column (3)--(4): area-weighted center of the searched skycells. 
(5): skycells searched (1,327 had mosaics; see text). 
(6): area observed in at least one band. 
(7): effective area in which a candidate could be selected (Section \ref{sec:data}). 
(8)--(10): median over searched skycells, 0.4 arcsec radius aperture; the 16th--84th percentile range is typically $\pm$0.15--0.3 mag (see Table \ref{tab:depth} for all available bands). 
(11): candidates in the catalog (select-0.2; break $\ge1.0$ mag in the first two fields, $\ge1.5$ mag elsewhere, $F213$-detected sources excluded in PID 1020 and PID 1089). 
(12): candidates with a ``breaker'' consensus (labels are frozen to those on 2026 December 16). 
Surface densities $N/A_{\rm eff}$ (deg$^{-2}$) of breaker consensus (and candidates) are PFAC 1,090 (2,630), EDF-S 1,160 (2,140), west of EDF-S 87 (395), and CAR-168 fields 110--190 (160--480).}
\end{deluxetable}

We adopt Level 3 (L3) ASDF mosaic images per visit, filter and skycell (\texttt{p\_visit\_coadd}) in a single visit from the public Amazon S3 bucket\footnote{\texttt{s3://stpubdata/roman/public/\{PID\}/L3/}} distributed from the NGRST Commissioning Datasets on 2026 December 9.
These public data are reprocessed by the \texttt{romancal} 1.2.0 pipeline, in which the stacking procedure removes most cosmic rays that remain in the Level 2 (L2) images. 
The resultant images are then projected onto a tangent plane of 0.00535 deg$^2$ termed a skycell (formatted as \texttt{<RA><Dec>x<X>y<Y>} following the optimized skymap tessellation; \citealt{Calabretta2007}).

In an early pilot run, we chose five survey programs as listed in Table \ref{tab:summary}, which amount to 1,327 skycells in total. 
Out of those, 87 and 25 cells are excluded due to poor coverage (less than 5\%) in every band and a lack of the required filters, respectively, which leaves 1,215 usable skycells ($A_{\rm obs}=5.2$ deg$^2$ or $A_{\rm eff}=4.2$ deg$^2$ in an effective area). 
The effective area is defined as a survey area where the 3 arcsec postage stamp (used for the cutout preview on the platform) is covered $\ge 98\%$, the position is not located near bright stars and detector gaps, and overlaps between skycells are counted once. 
Median fractions of bright star masks per skycell are 2--12\% in most fields, but relatively high (21--23\%) in the skycells of 239p06 and 228m03, and the EDF-S field.
Here, we used 17,440 visit mosaics and rejected 1,152 because they did not meet these criteria. 
Skycell and visit catalogs are available online along with the candidates \citep{Shimakawa2026}, which summarize details such as the available filters, imaging depths, fractions of the effective area, and number of candidates.
We should note that the number of skycell entries has increased significantly by the time of this writing because the candidate list has been kept updated.

\begin{deluxetable}{lccccccccl}
\tablecaption{Depth of the stacked images: median over searched skycells ($5\sigma$, 0.4 arcsec aperture radius). \label{tab:depth}}
\tablehead{\colhead{Field} & \colhead{F062} & \colhead{F087} & \colhead{F106} & \colhead{F129} & \colhead{F146} & \colhead{F158} & \colhead{F184} & \colhead{F213} & \colhead{$T_\mathrm{exp}$ / band (s), visits}}
\startdata
PFAC  & \nodata & 26.74 & 26.72 & 26.90 & \nodata & 27.17 & 26.87 & \nodata & 2,270--24,800, 1--15 \\
EDF-S & 26.84 & 26.63 & 26.50 & 26.47 & \nodata & 26.41 & 26.27 & \nodata & 2,450 (F184 3,260), 4 \\
\hline
West of EDF-S & 25.59 & 25.24 & 25.65 & 25.77 & \nodata & 25.83 & 25.38 & 25.01 & 370--1,770, 2--8 \\
Abell 3128 & 27.21 & \nodata & 26.47 & \nodata & 26.68 & 26.36 & \nodata & 25.55 & 2,180--6,450, 1 \\
\multicolumn{2}{l}{CAR-168: Backgrounds} & & & & & & & & \\
\quad 142p27 & 26.45 & 26.15 & 26.08 & 26.02 & \nodata & 26.02 & 25.83 & 25.28 & 1,620, 2 \\
\quad 156p18, 156p21 & 25.84 & 25.55 & 25.50 & 25.47 & \nodata & 25.45 & 25.35 & 24.93 & 844, 1 \\
\quad 156p09, 156p12 & 25.68 & 25.39 & 25.34 & 25.32 & \nodata & 25.29 & 25.20 & 24.85 & 822, 1 \\
\quad 228p38, 228p42 & 26.06 & 25.78 & 25.73 & 25.70 & \nodata & 25.68 & 25.68 & 25.03 & 824, 1 \\
\quad 228m03 & 26.22 & 25.87 & 25.79 & 25.74 & \nodata & 25.73 & 25.63 & 25.01 & 904, 1 \\
\quad 239p06 & 25.94 & 25.61 & 25.53 & 25.51 & \nodata & 25.49 & 25.43 & 24.97 & 893, 1 \\
\quad 248p76 & 26.61 & 26.29 & 26.24 & 26.20 & \nodata & 26.17 & 25.87 & 25.03 & 786, 1 \\
\quad 305m31 & 26.26 & 26.00 & 25.93 & 25.89 & \nodata & 25.86 & 25.66 & 24.99 & 799, 1 \\
\quad 336m09 & 26.09 & 25.80 & 25.72 & 25.68 & \nodata & 25.63 & 25.42 & 24.90 & 842, 1 \\
\enddata
\tablecomments{Last column: median exposure time and median number of visits used, per band. PFAC: F087 2,270 s (1 visit), F106 5,230 s (11), F129 6,170 s (4), F158 24,800 s (15), F184 14,600 s (8). West of EDF-S: F062 420 s, F087 370 s, F106 1,220 s, F129 1,300 s, F158 1,770 s, F184 and F213 1,440 s. Abell 3128: F062 6,450 s, F106, F158 and F213 2,770 s, F146 2,180 s. The 16th--84th percentile range over skycells is $\pm$0.1--0.2 mag in PID 1020 and EDF-S, up to $\pm$0.35 mag in PFAC and west of EDF-S.}
\end{deluxetable}

\subsection{Roman Level 4 catalogs} \label{sec:l4data}

While we do not use Level 4 (L4) catalogs and segmentation maps in the main analysis, we adopt them for a part of the survey field (721 skycells) to evaluate which of their columns are useful for efficiently removing labeled artifacts in Section~\ref{sec:l4}.

%% ====================================================================================================
\section{Candidate selection} \label{sec:pipeline}

\subsection{Detection and photometry} \label{sec:detection}

The composite images are made with the inverse-variance weighted mean of all visits of a filter in a skycell.
We note that the number of visits per filter is capped at 16 in the PFAC field to avoid consuming excessive data volume, which affects only its $F158$ band at the time of writing, which has 40 visits per skycell at the median (up to 47).
We stress that we can keep these visits with the longest exposures even within the cap, because the 16 visits retain 72\% of the total $F158$ exposure at the median value, meaning the stacked image is only $\sim0.18$ mag shallower than the full data. 
Therefore, this pruning does not limit the color selection as the $F158$ band here is already the deepest in the PFAC field (27.17 mag in $5\sigma$ depth; see Table~\ref{tab:depth}). 
Since the commissioning dataset includes data from before the final focus adjustment, we examined the point spread functions (PSFs) and rejected any data where the sharpness of bright compact sources was poor. % sharpness of bright compact sources, visits outside 0.85--1.25 of the filter median dropped when $\ge 50$ such sources. 

We then performed source detection on each stacked image from $F129$ and redder bands with our own implementation built on NumPy \citep{Harris2020} and the \texttt{ndimage} module of SciPy \citep{Virtanen2020}.
After subtracting a local sky background estimated as the median in blocks of 125 pixels, we extracted detections above a 3.5$\sigma$ threshold with at least six connected pixels after 1.5 pixel Gaussian smoothing. 
The flux-weighted centroid is regarded as the central position for each source, and the shape parameters used for the removal of elongated features (Section~\ref{sec:sel02}) are derived from the second moments in the segmented area. 
Source photometry is then obtained from a fixed 0.4 arcsec radius aperture assuming a zero point of 31.4 mag for all available bands, with the sky background from a 2.4--2.8 arcsec annulus. 
Flux errors are taken from the error array of the mosaics, summed in quadrature within the aperture and scaled in each band and skycell to the scatter of fluxes measured in 4,000 random apertures, which accounts for the pixel-to-pixel correlation. 
Although we do not perform aperture correction, it has little effect on the color selection in the 0.4 arcsec radius aperture ($\le3\%$ in flux density). 

It should be noted that we skip a deblending process in the pilot run and hence a detection that contains several peaks within 1 arcsec is treated as a single source. 
We made this choice for the following reasons in addition to reducing computational costs: (i) Our main targets are faint and compact, where most candidates have signal-to-noise ratios (S/N) $=5$--10 in the detection band and are single-peaked, as their half-light radii are comparable to the PSF or only marginally resolved. 
(ii) The deblending process also splits extended artifacts, such as diffraction spikes, persistence and the wings of bright stars, into several compact pieces, each of which may pass the color selection as a spurious dropout and extensively contaminate the sample for training a classifier. 
(iii) Neighboring sources outside 0.4 arcsec have little effect on the measured fluxes with a small fixed 0.4 arcsec radius aperture, and also potential candidates closer than 1 arcsec to each other are merged in our scheme (Section~\ref{sec:sel02}). 
The cost of this choice is that faint sources lying on the wings of brighter objects can be missed, because their region is merged with that of the brighter object and the centroid falls between the two.
%We implement \texttt{Photutils} \citep{Bradley2026} used in the \texttt{romancal} pipeline to recover such sources in the production version (Section~\ref{sec:production}).

\subsection{Selection of the pilot-run catalog (ver. select-0.2)} \label{sec:sel02}

As a pilot run toward the production version, we have divided the adopted survey programs into two groups based on their typical depths (Tables~\ref{tab:summary} and \ref{tab:depth}). 
One should note that the measured depths are slightly conservative (underestimated by about 15--25\%) since the random apertures in this pilot run were not strictly restricted to empty sky (to be fixed in the production version).
We then applied a dropout color selection of 1.0 mag for the two deep fields (PFAC and EDF-S) and 1.5 mag for the rest to sources with S/N $> 5$ in a detection band ($F129$, $F146$, $F158$, $F184$, or $F213$).
Here, for the bands bluer than the dropout band, we have added a criterion that at least two bands must be non-detections below the $2\sigma$ level.
We also exclude sources detected only in the $F213$ band except for the two deep fields because they are mostly artifacts.
Before sending to the RBM, we apply a basic artifact removal to highly elongated sources (axis ratio $>3$ and length $>1$ arcsec), objects located around saturated or bright stars, $3\times3$ arcsec$^2$ cutout stamps with coverage below 98\%, bright backgrounds ($>6\%$ of stamp pixels above $5\sigma$), and straight features across the cutout images.

\begin{figure*}
\epsscale{0.85}
\plotone{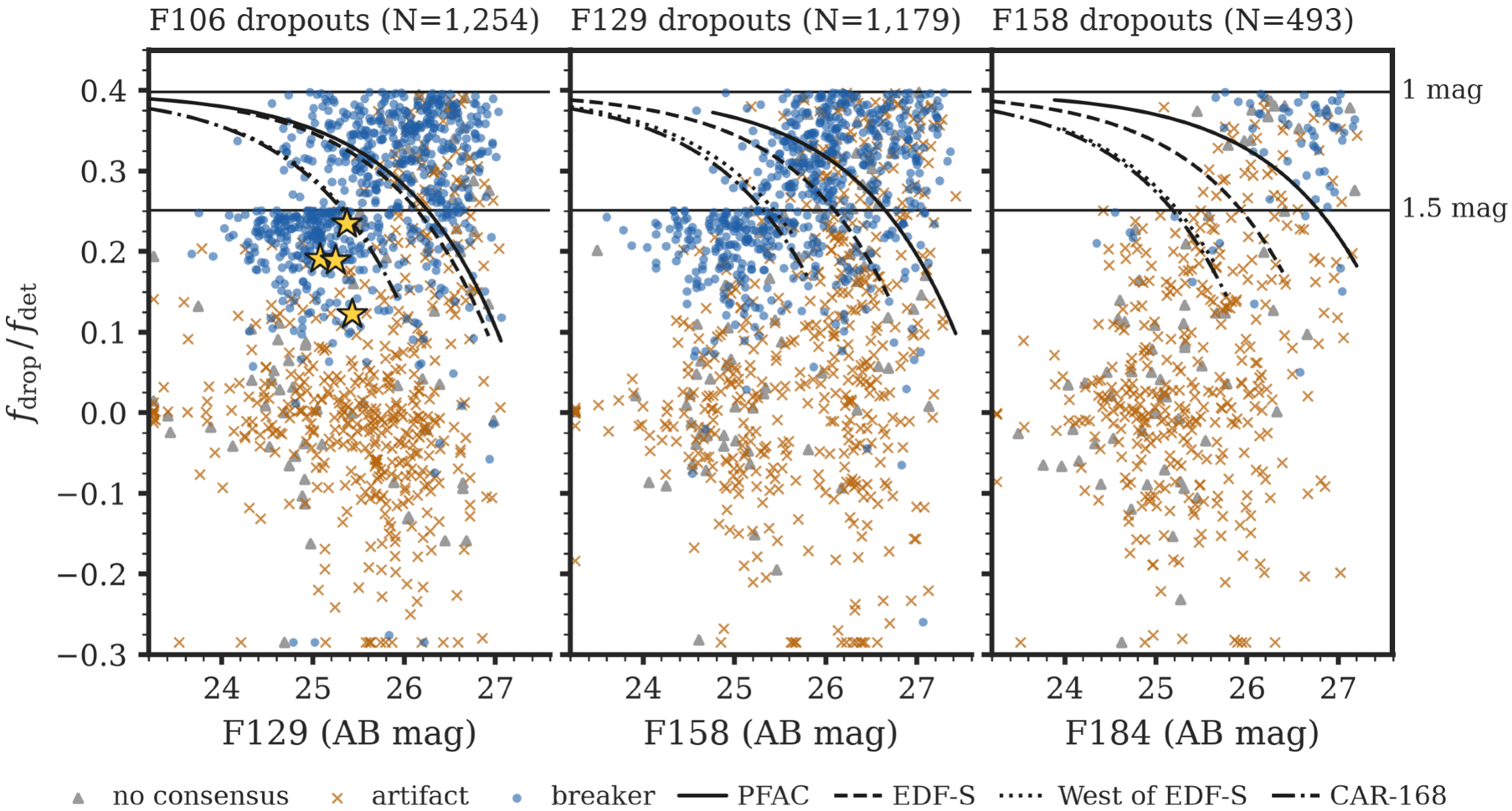}
\caption{Ratio of dropout to detection-band flux density against detection-band magnitude for the 2,926 candidates in the three main band pairs. 
Blue circles, orange crosses, and gray triangles indicate community labels (breaker, artifact, no consensus, respectively) with agreement of two or more users, fixed to those of 2026 December 16. 
Horizontal lines depict fixed breaks of 1 and 1.5 mag applied to the pilot run. 
Curves show the criteria in the production rule (Equation \ref{eq:margin}) for the median flux errors of each field. 
Star symbols are the four representatives shown in Fig.~\ref{fig:sed}. 
Points beyond the axes are drawn at the edge.}
\label{fig:ratio}
\end{figure*}

As a result, 2,931 candidates satisfy the above criteria.
The number densities per deg$^2$ are estimated to be 2,630 in PFAC, 2,140 in EDF-S, 395 in west of EDF-S, 287 in CAR-168 fields (160--480 from field to field), and 240 in Abell 3128, respectively.
However, it should be noted that the selection criteria and depths are not homogeneous across the survey fields and hence these values are not particularly meaningful.
The color--magnitude plots for the selected candidates are presented in Fig.~\ref{fig:ratio}.
We assigned IDs to these selected candidates according to their coordinates (RBM-Jhhmmss.s$\pm$ddmmss).
We preliminarily performed a cross-check against 761 spectroscopically confirmed high-redshift ($z\ge7$) and quiescent galaxies ($1<z<5$) reported by DJA NIRSpec \citep{Brammer2025,Valentino2025} and DeepDive \citep{Ito2026,Ito2026cat}, respectively, but none of them matched our selected sources.

We also compared the catalog with two independent lists of candidates in the PFAC field that appeared during the pilot run.
The UV-luminous candidate at $z\simeq8.7$ reported by \citet{Li2026} is detected in our $F129$ stacked image with S/N $=16$--20 and a break of 1.9 mag against $F106$, which satisfies all the color criteria. 
Nevertheless, it was removed during the pre-processing artifact rejection in the pilot run due to two neighboring foreground sources on the cutout image.
Among the 59 candidates of \citet{Kokorev2026} in this field, only four are matched to our catalog.
In order to investigate the cause, we examined the 16 unmatched candidates brighter than 26.6 mag in the $F158$ band. 
We then found that eight have S/N $<5$ in $F129$ (2.4--4.9), five have a break smaller than 1 mag (0.7--1.0 mag), two have no detection peak in our stacked image (one of them lies where F087 was not observed), and the last one is the candidate of \citet{Li2026}.
Thus, we conclude that the different selections are the primary cause of this mismatch. 
Their selection is based on photometric redshifts of sources detected in the $F158$ band, and they lie at $z_{\rm phot}=8.0$--10.1, where the Lyman break falls within the $F129$ band.
Such a source is too faint in $F129$, which is shallower than $F158$ in this field (Table~\ref{tab:depth}), to be selected as an $F106$ dropout, while its break between $F129$ and $F158$ stays below our threshold.
Because our pilot run selects break galaxies across adjacent bands only, our sample is incomplete in this redshift range (see also Section~\ref{sec:bright} and Fig.~\ref{fig:pz}).
Both issues are partially addressed in the production version (Section~\ref{sec:sel03}).

%% ====================================================================================================
\section{Community labels and artifact classification} \label{sec:site}

The candidates selected in Section~\ref{sec:pipeline} were published on the RBM website for visual classification by the community. This section describes the site and the labels collected in its first week (Section~\ref{sec:design}), cuts on the Level 4 catalog columns that separate artifacts from real sources (Section~\ref{sec:l4}), a classifier trained on the labels (Section~\ref{sec:classifier}), and the candidates that remain after artifact removal (Section~\ref{sec:bright}).

\subsection{System design} \label{sec:design}

\begin{figure*}
\epsscale{0.85}
\plotone{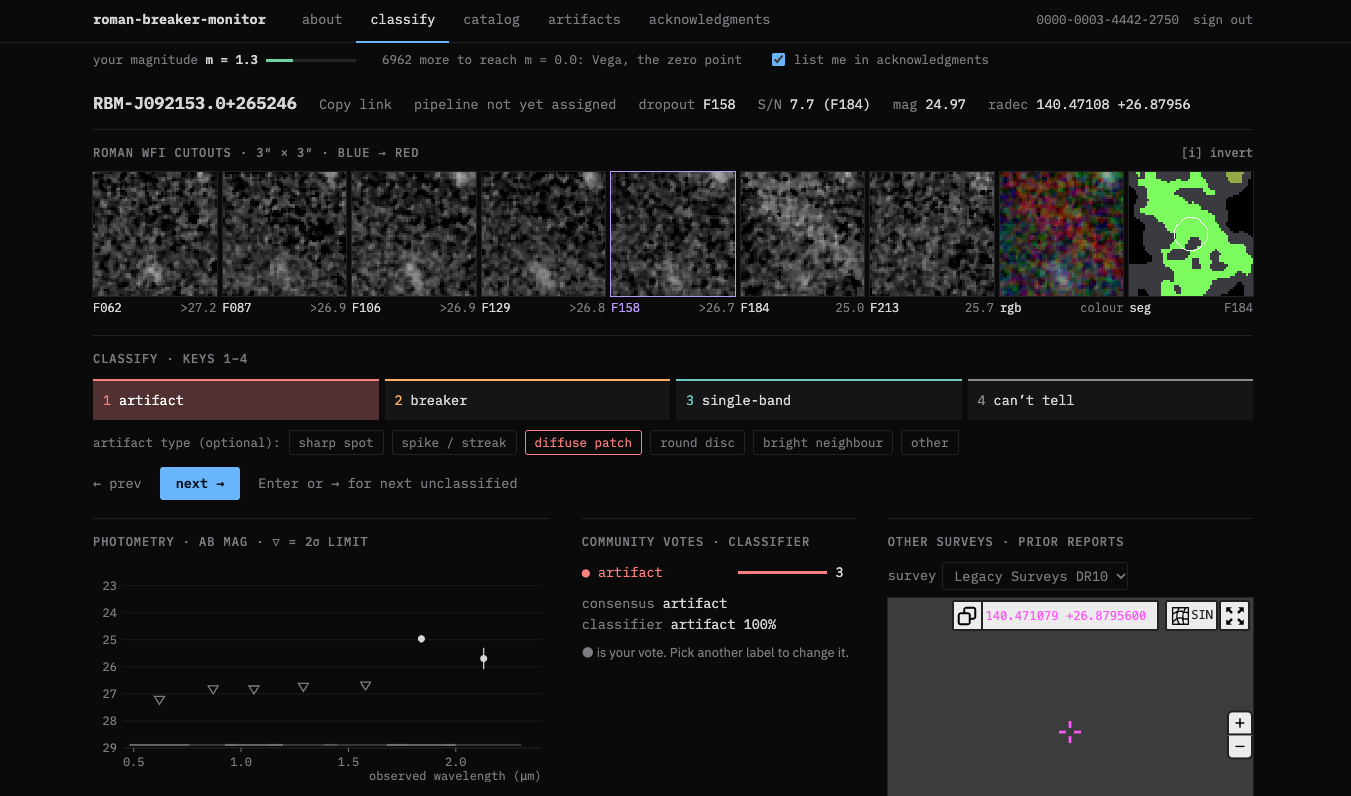}
\caption{The label selection screen on the website platform during the pilot run.
We here use one of the artifacts as an example.
One should note that the details may slightly differ from the production version. \label{fig:ui}}
\end{figure*}

Our web platform\footnote{\url{https://romanbreakers.org}} consists of a static front end built with Next.js and a PostgreSQL back end. 
On the ``classify'' page, cutout stamps of a random candidate are presented for all available bands, together with an RGB composite, the segmentation map, and the spectral energy distribution (SED) as shown in Figure~\ref{fig:ui}. 
The page also shows the surroundings of the candidate in an Aladin Lite viewer \citep{Boch2014,Baumann2022}, so that users can check for a bright star, a nearby galaxy, or an optical counterpart.
Its default layer is the color image of the DESI Legacy Imaging Surveys Data Release 11 \citep[DR11;][]{Dey2019}, and the viewer also provides those from Pan-STARRS \citep[][DR1]{Chambers2016}, HSC-SSP \citep[DR2]{Aihara2019}, and unWISE \citep{Lang2014}.

In the pilot run, ORCID-authenticated users can vote for one of ``artifact'', ``breaker'', ``single-band'', or ``can't tell'' refers to galaxies that exhibit a dropout or break, while ``single-band'' refers to cases where the object is bright in only one band such as galaxies dominated by strong emission lines or transient objects. 
If an object does not fit into any of the three aforementioned categories, or if it is difficult to determine its classification, users should select ``can't tell''. 
Once they click on any of these labels, they can see votes of other users (if any votes have been cast) and the classifier score (Section~\ref{sec:classifier}).
Until then, they are hidden so that the votes can be independent of each other. 
For the artifact, users can further choose one of six sub-labels for the artifact type according to its appearance (sharp spot, spike or streak, diffuse patch, round disc, bright neighbor, or other). 
A candidate has a consensus label when it has at least two votes and its leading label holds at least 60\% of them. 
Users who have made a hundred or more classifications are listed on the acknowledgments page if they approve it.

As the candidates and labels are updated on an ongoing basis, all label statistics in this paper are frozen at the export of 2026 December 16, 02:48 UT, one week after the site opened \citep[same as version 3 in Zenodo;][]{Shimakawa2026}. 
This version\footnote{\dataset[doi:10.5281/zenodo.25274014]} contains the candidate catalog (2,931 rows with positions, selection, photometry, vote counts, consensus, and classifier score), the skycell table (1,327 rows), and the table of visit mosaics (18,592 rows). 
Votes are released as counts only, without user identifiers. 
Later versions are released under a single DOI that always resolves to the latest one\footnote{\dataset[doi:10.5281/zenodo.25125355]}. 
By then, 7,457 classification votes had been collected and each of the 2,931 candidates had received at least two, consisting of 3,517 votes for breaker, 3,435 for artifact, 309 for can't tell, and 196 for single-band. 
A consensus of two or more researchers was reached as breaker for 1,380 candidates, as artifact for 1,319, as can't tell for 53, and as single-band for 45, whereas we found that 134 remained split. 
The CAR-168 336m09 skycells are located at an ecliptic latitude of $+1^\circ$ (Table \ref{tab:summary}).
In this field, 99 of the 167 candidates are detected in a single band only, many of which are likely moving objects. 
Notably, among the candidates with a breaker or artifact consensus, there is a clear trend in the artifact fraction with respect to the S/N in the detection band: 72\% at S/N $=5$--6 ($N=610$), 62\% at 6--7 ($N=400$), and 44\% at 7--10 ($N=946$), compared with 30\% for bright sources at S/N $>10$ ($N=743$). 
The visual classification practically separates real sources from artifacts, while it is difficult to distinguish Lyman breaks from Balmer breaks with the cutout stamps and the photometric SED alone. 

\begin{deluxetable}{llc}
\tabletypesize{\scriptsize}
\tablecaption{Artifact types and vote counts among consensus artifacts by a majority vote (labels frozen version 3). \label{tab:types}}
\tablehead{\colhead{Type} & \colhead{Appearance} & \colhead{$N$}}
\startdata
Sharp spot & 1--few pixels, sharper than PSF & 537\\
Spike or streak & straight feature in several bands & 342\\
Round disc & flat round patch in one band & 95\\
Diffuse patch or band & wider than the PSF, no core & 57 \\
Bright neighbor & wing or halo of a bright object & 16 \\
Other / none & & 30/242\\
\enddata
\end{deluxetable}

\begin{figure*}
\epsscale{0.85}
\plotone{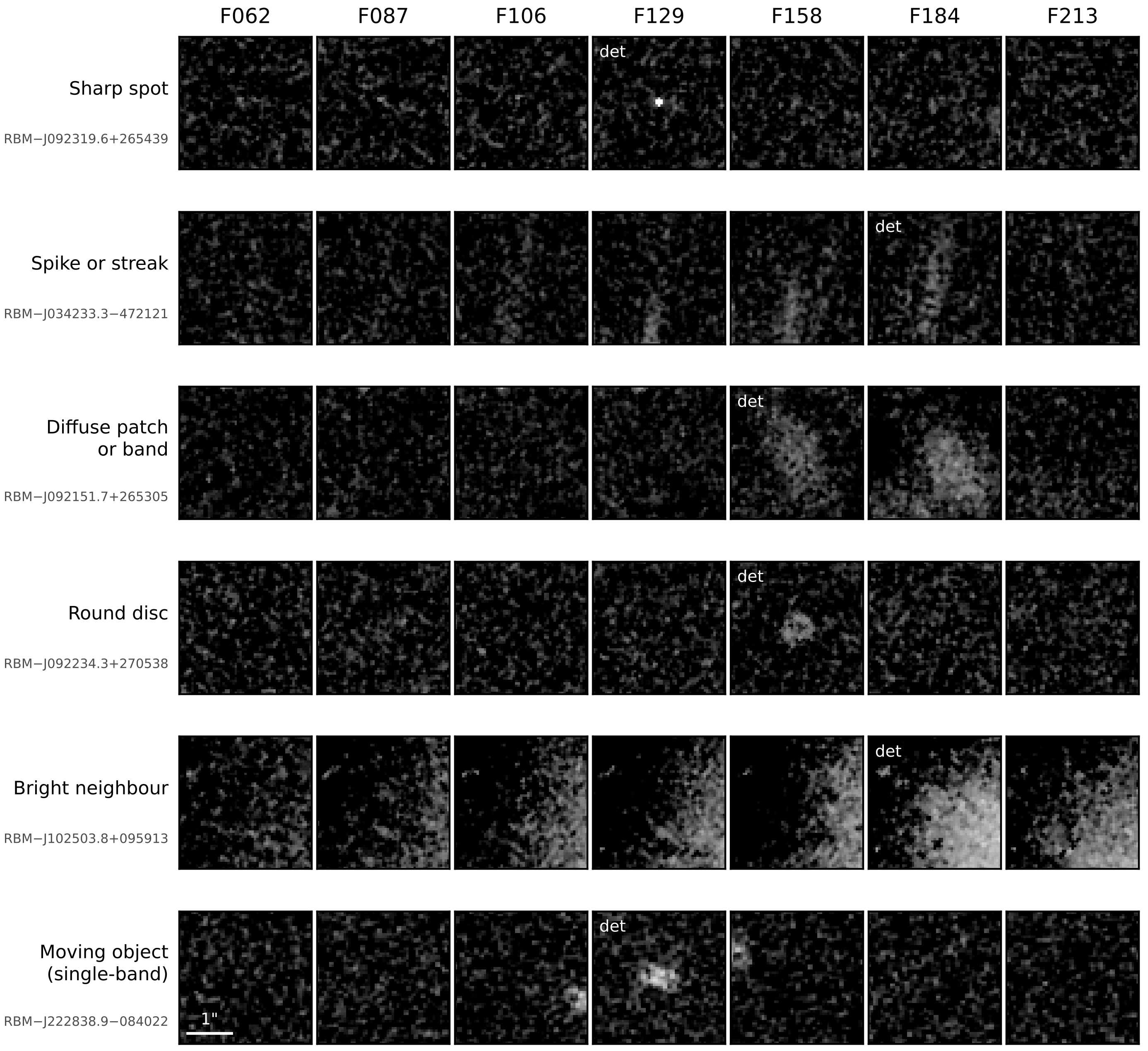}
\centering
\caption{Examples of the five artifact types assigned by the users (Table~\ref{tab:types}) and of a moving object. 
Each row shows one candidate in the seven bands, where the postage stamps are 3 arcsec on a side, with north up and east to the left, and are drawn from the stacked images on the same asinh scale. 
The detection band is marked ``det''. 
From the top to the fifth row, a sharp spot, a spike or streak, a diffuse patch, a round disc, and a detection on the wing of a bright neighbor are shown, respectively (see also Table~\ref{tab:types}). 
The bottom row is a moving object (a short trail whose position shifts from band to band). 
Such objects were filed under the single-band label in the pilot run, whereas we exclude them in the production version. 
\label{fig:artifacts}}
\end{figure*}

Table~\ref{tab:types} describes the artifact types of the 1,319 consensus artifacts and the breakdown of the collected votes, and an example of each type is presented in Figure~\ref{fig:artifacts}. 
Among the five artifact types defined in Table~\ref{tab:types}, sharp spots are the most common (537) in the current catalog, followed by spikes or streaks (342), round discs (95), diffuse patches (57), and bright neighbors (16).
Although the remaining 242 artifacts have no type, we note that this class is a mix of those that were simply left unclassified, since the type is optional, and those for which it was unclear which category they should be assigned to.
The artifacts page of the website provides removal recipes for the Level 3 mosaics in the pilot run, specifically, based on the shape of the footprint, a score for straight lines, zones around bright stars, stamp edges and crowded backgrounds in bands that should be dark, and the rejection of poor visits. 
However, we found that these provisional prescriptions are do not work well for sharp spots and for diffuse patches and discs (Table~\ref{tab:types}), suggesting that the visual inspection is still important.

%% ====================================================================================================
\subsection{Selection cut utilizing Level 4 catalog columns} \label{sec:l4}

Since L4 products are also expected to contain a significant number of artifacts, we used the collected labels to test which columns in the L4 catalog could be useful to reject them.
The L4 source catalogs (Section~\ref{sec:l4data}) contain shape and PSF-fitting columns that our pilot run did not measure. 
We examined whether these columns can separate artifacts from real sources using the collected labels as below. 
We first cross-matched the consensus candidates (974 artifacts and 1,322 breakers) to the L4 sources of their detection band within 0.2 arcsec. 
A counterpart is found in at least one visit for 714 artifacts and 1,300 breakers, and only these are evaluated below; the remaining 260 artifacts (26.7\%) and 22 breakers (1.7\%) have no L4 counterpart and would not enter a sample drawn from the L4 catalogs. 
We stress that this test is a relative assessment of the L4 columns and not a recipe that cleans an L4 sample: the L4 catalogs contain many more detections than our own, most of the artifacts among them carry no label here, and the fractions given below refer to our labeled artifacts only. 
For the matched sources, the L4 aperture fluxes agree well with our measurements (median difference of $-0.03$ mag), whereas the S/N computed from \texttt{aper04\_flux\_err} is about 1.5 times higher than ours from random apertures.

Table~\ref{tab:l4cuts} summarizes our currently recommended (although not perfect) approaches for removing cross-matched artifacts. 
We found that a threshold with \texttt{psf\_gof} $>3$ can efficiently remove 51.3\% of the matched artifacts and 2.1\% of the matched breakers, and \texttt{ellipticity} $>0.7$ rejects 8.4\% of the artifacts and no breaker. 
As a result, either of the two flags can exclude 59.4\% of the artifacts (424) at the cost of 2.1\% of the breakers (27). 
More specifically, they work mainly on sharp spots (85\% flagged) and much less on spikes (19\%), round discs (7\%), and diffuse patches (0\%). 
We note that the largest ellipticity among the breakers is 0.63 in the current dataset, and a cut at \texttt{ellipticity} $>0.5$ would flag 19\% of the artifacts (134) and 1.2\% of the breakers (16).

On the other hand, it turned out that the flags which appeared potentially useful (\texttt{warning\_flags}, \texttt{image\_flags}, and \texttt{psf\_flags}) were zero in most of the matched artifacts. 
In fact, they are nonzero for only 0.26\% (\texttt{warning\_flags}), 0\% (\texttt{image\_flags}), and 2.4\% (\texttt{psf\_flags}) of random L4 sources. 
We also checked \texttt{roundness1}, but it does not help to remove the matched artifacts. 
Furthermore, checking for detection across multiple visits does not work well as the L4 catalogs have no footprint information. 
In such a case, the L4 catalogs alone cannot distinguish whether a source is undetected in a visit or is simply outside the field of view for that visit.

\begin{table}
%\centering
\caption{Flag cuts on L4 columns applied to our sample with an L4 counterpart in their detection band (714 artifacts and 1,300 breakers with a consensus). 
We note that the L4 catalogs contain many more detections than ours, including many artifacts without labels, and thus the quoted fractions here do not give the purity of a sample selected from L4.}
\label{tab:l4cuts}
\begin{tabular}{lcc}
\hline
Cut & Artifacts & Breakers \\
\hline
\texttt{psf\_gof}$>$3 & 51.3\% (366) & 2.1\% (27) \\
\texttt{ellipticity}$>$0.7 & 8.4\% (60) & 0 \\
\hline
either of the two & 59.4\% (424) & 2.1\% (27) \\
\hline
\end{tabular}
\end{table}

%% ====================================================================================================
\subsection{Classifier} \label{sec:classifier}

We trained a lightweight classifier on the consensus labels to separate artifacts from real sources as the first stage. 
We here adopt a gradient-boosted tree model (\texttt{HistGradientBoostingClassifier} of scikit-learn \citep{Pedregosa2011}, with 300 iterations, a learning rate of 0.06, 15 leaves, and an L2 regularization of 1.0). 
Two types of inputs from the L3 data are used: (i) the photometry of the pipeline, namely the S/N in each band, the break margins, the flux ratio and the S/N of the next redder band, and the number of visits; and (ii) summary statistics of the 3 arcsec stamps in the dropout, detection, and next redder bands (peak, concentration, size, elongation, offset, fractions of bright pixels, and the correlation between the detection and cutouts in the red bands), meaning that we do not send the direct images to the classifier. 
We do not employ an image-based neural network because of the small data set and the simple task. 
The training set consists of the 2,699 candidates with an artifact or breaker consensus (1,319 and 1,380, respectively) in 697 skycells. The performance is evaluated by five-fold cross-validation grouped by skycell, and by leaving one field out.

The results of the pilot test are summarized in Table~\ref{tab:clf}.
The classifier reaches an area under the curve (AUC) of 0.997 and removes 97.6\% of the artifacts at a loss of 2\% of the real objects (98.5\% at a loss of 5\%). 
The photometry alone gives an AUC of 0.988 and the cutout statistics alone 0.995. 
The strongest single features are the flux ratio of the next redder band to the detection band (AUC of 0.977 alone) and the S/N of that band (0.974), followed by the correlation between the detection and red postage stamps (0.942). 
Since an artifact is often seen in a single band, the classification performance slightly drops where no redder band exists. 
This performance test shows that in the HLWAS medium tier, where only $F106$, $F129$, and $F158$ are available, the AUC is 0.999 for $F129$-detected candidates but 0.982 for $F158$-detected ones.

We also confirmed that the classification performance is stable across survey programs, S/N, and detection bands. 
For instance, the AUC is 1.000 for the CAR-168 fields ($N=719$), 0.998 for EDF-S ($N=982$), 1.000 for west of EDF-S ($N=158$), and 0.975 for PFAC ($N=835$). 
Besides, the AUC is estimated to be 0.992, 0.997, 0.995, and 0.999 at S/N $=5$--6, 6--7, 7--10, and $>10$, and 0.999, 0.994, and 0.992 for candidates detected in $F129$, $F158$, and $F184$, respectively. 
At a loss of 5\% of the real sources, the classifier can remove 99\% of the sharp spots, 96\% of the spikes, 98\% of the round discs, 100\% of the diffuse patches, and 88\% of the bright neighbors.
We then applied the adopted classifier model (with photometry and stamp statistics) to all 2,931 candidates, where we used out-of-fold scores for candidates whose labels were used in the model training. 
It shows that 1,381 candidates have an artifact probability below 0.05 and 1,395 above 0.95, and 1,466 are below 0.5. 
At this threshold, 26 of the 1,380 consensus breakers are classified as artifacts and 35 of the 1,319 consensus artifacts as real objects.

\begin{deluxetable}{lccc}
\tablecaption{Classification performance of the stage-1 classifier for separating artifacts from real objects, based on 5-fold cross-validation by skycell (labels are fixed to those on 2026 December 16; $N=2{,}699$). \label{tab:clf}}
\tablehead{\colhead{Features} & \colhead{AUC} & \colhead{Artifacts removed} & \colhead{Artifacts removed} \\ \colhead{} & \colhead{} & \colhead{at 2\% object loss} & \colhead{at 5\% object loss}}
\startdata
Photometry only & 0.988 & 88.7\% & 94.7\% \\
Stamp statistics only & 0.995 & 96.4\% & 98.0\% \\
Photometry + stamp statistics (adopted model) & 0.997 & 97.6\% & 98.5\% \\
Stamp pixels (40 principal components) & 0.993 & 95.1\% & 97.5\% \\
\hline
\multicolumn{4}{c}{Three bands only ($F106$, $F129$, $F158$), as in the HLWAS medium tier} \\
$F129$-detected, photometry + stamps ($N=1{,}172$) & 0.999 & 97.9\% & 98.9\% \\
$F129$-detected, photometry only & 0.984 & 87.0\% & 90.5\% \\
$F158$-detected, no redder band ($N=1{,}095$), photometry + stamps & 0.982 & 84.1\% & 91.0\% \\
$F158$-detected, photometry only & 0.914 & 52.8\% & 65.1\% \\
\enddata
\end{deluxetable}

\subsection{Candidates after artifact removal} \label{sec:bright}

We extract reliable breaker candidates in two ways, i.e., with the community consensus or with the classifier. 
Based on the consensus of the researchers' votes, 1,319 of the 2,931 candidates are artifacts and the remaining 1,612 are classified into 1,380 breakers, 134 split (into one-one-one pairs), 53 can't tell, and 45 single-band.
On the other hand, the classifier can be applied to all available candidates, and keeps 1,466 candidates with an artifact probability below 0.5, including 1,354 of the 1,380 consensus breakers and 35 of the 1,319 consensus artifacts (Table~\ref{tab:clean}). 
We find that the fraction kept depends strongly on the detection band. 
This is because 733 of 1,254 candidates detected in the $F129$ band and 655 of 1,180 detected in the $F158$ band are kept, but only 76 of 493 in the $F184$ band. 
This shows that detections in the reddest available band are almost all artifacts in our sample, since no redder band can validate the source detection. 

\begin{table}
\centering
\caption{Candidates before and after artifact removal (labels are fixed to 2026 December 16).
$N_{\rm art}$ and $N_{\rm br}$ show the number of artifact and breaker consensus, respectively. 
$N_{\rm clf}$ is the number kept by the classifier with score $p>0.5$ (out-of-fold scores for candidates with a consensus). The columns give the number of candidates, $N_{\rm art}$, and $N_{\rm br}$, with $N_{\rm clf}$ in parentheses.}
\label{tab:clean}
\begin{tabular}{lrrr}
\hline
Field & Candidate & Artifact & \multicolumn{1}{c}{Breaker} \\
\hline
PFAC & 877 & 473 & 362 (392) \\ % & 1,177 \\
EDF-S & 1,051 & 413 & 569 (615) \\ % & 1,251 \\
West of EDF-S & 168 & 121 & 37 (41) \\ % & 97 \\
Abell 3128 & 5 & 1 & 4 (2) \\ % & 96 \\
\hline
\multicolumn{2}{l}{CAR-168: Backgrounds} & & \\ % & \\
\quad 142p27 & 73 & 25 & 45 (46) \\ % & 121 \\
\quad 156p18, 156p21 & 55 & 12 & 41 (42) \\ % & 119 \\
\quad 156p09, 156p12 & 80 & 26 & 49 (50) \\ % & 141 \\
\quad 228p38, 228p42 & 115 & 54 & 55 (56) \\ % & 161 \\
\quad 228m03 & 62 & 29 & 29 (30) \\ % & 136 \\
\quad 239p06 & 61 & 25 & 31 (31) \\ % & 148 \\
\quad 248p76 & 114 & 69 & 38 (39) \\ % & 114 \\
\quad 305m31 & 103 & 35 & 64 (64) \\ % & 189 \\
\quad 336m09 & 167 & 36 & 56 (58) \\ % & 165 \\
\hline
Total & 2,931 & 1,319 & 1,380 (1,466) \\ % & 352 \\
\hline
\end{tabular}
\end{table}

To illustrate what the candidates are likely to be, i.e., Lyman or Balmer break galaxies, we derived photometric redshifts for all 1,380 candidates with a breaker consensus using EAZY \citep{Brammer2008,Brammer2021}. 
We used the 0.4 arcsec radius aperture fluxes of the catalog as measured, including negative values, after correcting for the Galactic extinction \citep{Schlegel1998,Fitzpatrick1999,Schlafly2011}. 
We here adopted the \texttt{corr\_sfhz\_13} templates, interpolated between their tabulated redshifts, over $z=0.01$--12 with a systematic error of 5\% added to the fluxes. 
We then ran the fitting twice, with and without a magnitude prior distributed with EAZY (\texttt{prior\_F160W\_TAO}) applied in the $F158$ band.

\begin{figure}
\epsscale{1.1}
\plotone{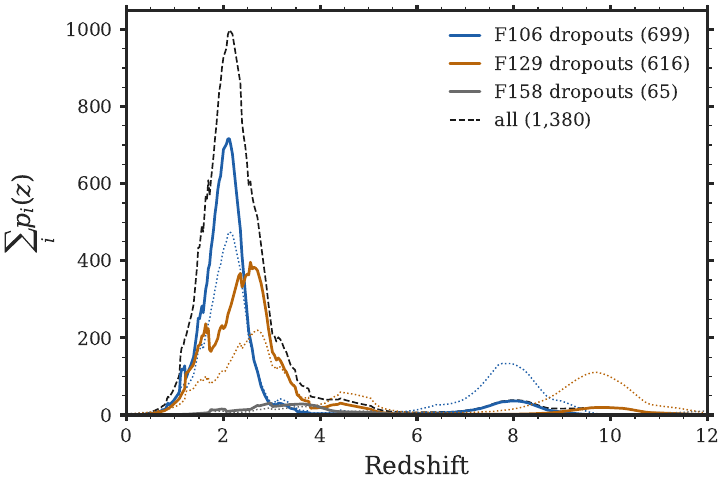}
\caption{Sum of the photometric-redshift probability distributions of the 1,380 candidates with a breaker consensus, for the $F106$ (blue), $F129$ (orange), and $F158$ (gray) dropouts and for all of them (black dashed line). 
Each distribution is normalized to unity before summing, so that the area under a curve equals the number of objects. 
Solid lines show the fits with the magnitude prior and thin dotted lines those without a prior. 
The two peaks of each curve correspond to the Balmer and Lyman break solutions. \label{fig:pz}}
\end{figure}

Figure~\ref{fig:pz} shows the sum of the redshift probability distributions for each dropout band. With five to seven bands and no data blueward of F062, each candidate has two solutions, a Balmer break at low redshift and a Lyman break at high redshift, and thus the sums are bimodal as expected. 
The lower-$z$ peaks are at $z\approx2.1$, 2.6--2.7, and 3.0--3.7 for the $F106$, $F129$, and $F158$ dropouts, and the higher-$z$ peaks are at $z\approx8.0$, 9.7, and 5.1, respectively. 
We note that the relative weight of the two solutions depends strongly on the prior. 
Without a prior, the probability summed over all candidates corresponds to 812 objects at $z=1$--4 and 448 at $z>6$, and 404 candidates have $P(z>5)>0.5$ (32\%, 38\%, and 27\% of the summed probability of the $F106$, $F129$, and $F158$ dropouts lies at $z>5$). 
With the prior, these become 1,219 and 95 objects, and 53 candidates have $P(z>5)>0.5$ (8\%, 7\%, and 7\%), because the prior strongly disfavors bright galaxies at $z>6$. 
That said, there remains debate regarding whether a prior distribution should be incorporated and, if so, what its accuracy should be \citep{Benitez2000,Finkelstein2022,Wang2023,Donnan2026}, and thus we regard these two cases as bounds. 
In either case, the majority of the breakers are consistent with Balmer-break galaxies at $z\approx2$--3, as expected from their moderate breaks (Section~\ref{sec:sel02}), and these distributions should not be read as redshift distributions of a selected sample.
We further note that the lower-$z$ solution is not necessarily a normal Balmer-break or dusty star-forming galaxy, as some of these candidates could be little red dots (LRDs; \citealt{Matthee2024,Sun2026}), whose Balmer break and red rest-frame optical continuum produce a similar dropout at $z\approx2$--4. 
With the limited photometry available at this stage, five to seven broad bands that end at $F184$ or $F213$, we cannot clearly distinguish between high-$z$ Lyman-break galaxies, Balmer-break galaxies at $z\sim2$, and LRDs.

\begin{figure*}
\epsscale{0.85}
\plotone{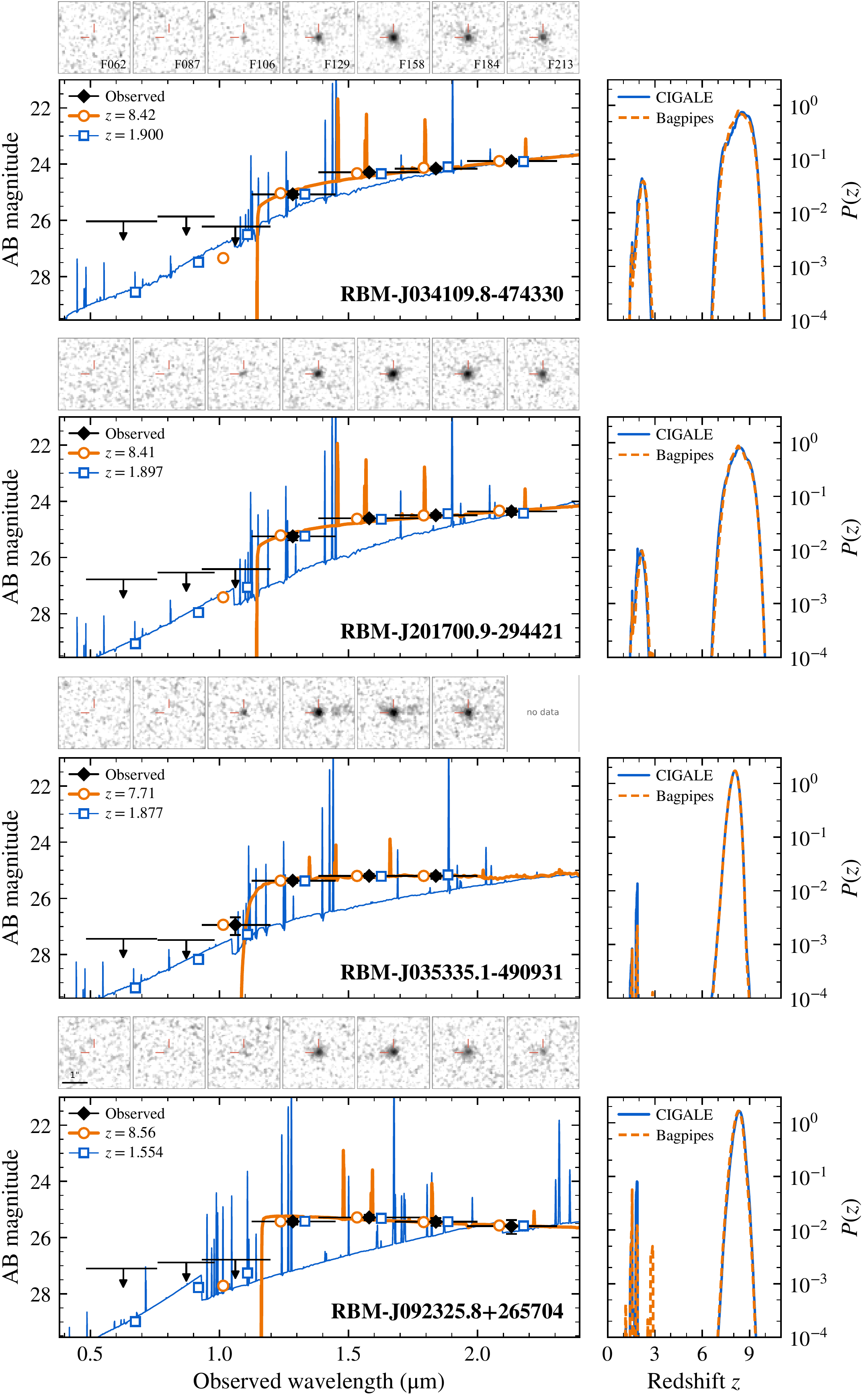}
\caption{Best-fit SEDs for LBGs and lower-$z$ interlopers (left) and photometric-redshift PDFs (right) of four $F129$-luminous $F106$-dropout candidates. 
Cutout images in the available bands are shown at the top of each panel. \label{fig:sed}}
\end{figure*}

Figure~\ref{fig:sed} shows four examples of $F129$-luminous $F106$ dropouts with a breaker consensus that are kept by the classifier, one each from west of EDF-S, the CAR-168 305m31 field, EDF-S, and the CAR-168 142p27 field (Table~\ref{tab:summary}). 
They have S/N $\ge3$ detections in both $F158$ and $F184$ and a flat SED redward of the break, and show no flux in the composite images of the $F062$ and $F087$ mosaics ($+0.2$ to $+1.3\sigma$ in a 0.25 arcsec radius aperture). 
%Among such objects, the four were picked by eye for the shape of their SEDs. They illustrate the content of the catalog and are not a selected Lyman-break sample. 
The photometric redshifts give best high-$z$ solutions of $z=8.42$, 8.41, 7.71, and 8.56, each with a low-$z$ solution at $z=1.90$, 1.90, 1.88, and 1.55. 
The two brighter objects, RBM-J034109.8$-$474330 and RBM-J201700.9$-$294421, are relatively red in $F129-F158$ (0.78 and 0.64 mag), and their redshift distributions are broader over $z\approx7$--10 with a secondary peak at $z\approx1.9$. 
The other two sources, RBM-J035335.1$-$490931 and RBM-J092325.8$+$265704, are flat redward of the break feature and have a narrower peak at the higher-$z$ solution. 
The last one is detected in $F129$, $F158$, and $F184$ in both of its two visits, which are eight days apart, with a centroid shift of $\le0.07$ arcsec, and the UV absolute magnitude is $M_{\rm UV}\approx-22$ if it lies at $z\approx8.5$. 
One concern is that it has a marginal $2.4\sigma$ detection in the $F087$ band in the first visit, where none is expected at $z\approx8.5$. 
We stress that colors alone do not fully exclude brown dwarfs, and that spectroscopic follow-up is critical to confirm any of these objects.

%% ====================================================================================================
\section{Production version} \label{sec:production}

The pilot run was designed to collect labels quickly, and its selection was tuned field by field.
For the survey data, which start in 2027 January, we adopt a single selection rule for all fields and an automated weekly cycle.
We also reprocessed the commissioning fields in the same way as shown below, and will soon release the result as version 4, with updated labels and classifiers.
We note that Abell 3128 is not included because it lacks $F129$ and thus has no usable band pair, and additional $F129$ data from program 1028 are combined into the PFAC field.

Detection and photometry follow Section~\ref{sec:detection} with four changes.
First, sources are detected on the maximum of the S/N images of the detection bands and deblended with \texttt{Photutils} \citep{Bradley2026}.
Second, groups of up to 12 connected pixels that stand out in a single visit (hot pixels and cosmic rays) are left out in the stacking process.
Third, a source is not cataloged if its $0\farcs4$ aperture is only partly observed in any band as it may mimic a dropout.
Fourth, detected sources within bright-star masks are excluded.
The star mask radius is given by $26\farcs1\times10^{-0.157\,(G-14)}$ around each Gaia DR3 star \citep{Gaia2023} with $G<18$, up to $100\arcsec$ ($G\sim10$).
This relation was fitted in the EDF-S field to the radius within which candidates are in excess around Gaia DR3 stars.
We confirmed that this trend also holds in the other fields, where the mask fractions range from 8\% to 25\% and the number density of candidates inside these masks increases by a factor of 1.5--4.5 (2.2 at the median, and 4.2--4.5 in the two deep fields).
Nevertheless, diffraction spikes still contaminate the sample and such artifacts are left to the classifier.
Besides, stars just fainter than the magnitude limit of the masks produce false bright candidates, because the rejection of single-visit pixels can remove part of their core in the dropout band.
Therefore, we exclude sources brighter than 20~mag in the detection band, which is brighter than a galaxy of $\sim10^{12}\,M_\odot$ at $z=2$.
This bright-end magnitude cut removes 39 candidates in the commissioning fields, 38 of which are Gaia stars with $G=18$--20.3.
To summarize, the reprocessed 12 fields cover 5.43~deg$^2$ or 4.60~deg$^2$ in the effective area excluding the bright star masks (Section~\ref{sec:sel03}).

\subsection{Selection (ver. select-0.3)} \label{sec:sel03}

The fixed break thresholds of the pilot run (1 mag in the deep fields and 1.5 mag elsewhere; Section~\ref{sec:sel02}) have two drawbacks.
Whether a source passes depends on the depth of its field.
In addition, the break of a source undetected in the dropout band is measured against the $2\sigma$ limit of that band, and the number of candidates therefore grows rapidly in shallower data.

The production rule instead requires the break to exceed $B_0$ at a significance of $k\sigma$, using the measured aperture flux densities and errors:
{\setlength{\jot}{10pt}
\begin{align}
& Z_{\rm det} = \dfrac{\fdet}{\sdet} > 5, \nonumber \\
& Z_{\rm drop} = \dfrac{r_0\,\fdet - \fdrop}{\sqrt{\sdrop^2 + r_0^2\,\sdet^2}} \ge k, \label{eq:margin} \\
& Z_{\rm red} = \dfrac{r_1\,\fdet - f_{\rm red}}{\sqrt{e_{\rm red}^2 + r_1^2\,\sdet^2}}, \nonumber \\
& r_0 = 10^{-0.4 B_0},\quad B_0 = 1.0,\quad k = 1,\quad r_1 = 10^{+0.2}, \nonumber
\end{align}
}
where $f$ and $e$ are the fluxes and errors in the $0\farcs4$ aperture (\texttt{f04\_X}, \texttt{e04\_X}) of the detection, dropout and red bands, and $Z_{\rm det}$, $Z_{\rm drop}$ and $Z_{\rm red}$ are the catalog columns \texttt{Z\_det}, \texttt{Z\_drop} and \texttt{Z\_red} (Table~\ref{tab:columns}).
In this scheme, a sufficiently bright source can satisfy the threshold of $B_0=1$ mag and $k=1$ at an observed break of $\sim1$ mag.
On the other hand, a lower S/N source requires a larger break, e.g., 1.84, 1.53 and 1.34 mag at S/N $=5$, 7 and 10 for equal depths in the two bands (Table~\ref{tab:reqbreak}).
A Monte Carlo test with Gaussian errors and equal depths shows that, at S/N $=7$ for instance, a source with a true break of 0.7 mag passes the fixed 1 mag threshold with a probability of 20\% but only 3\% with Equation~\ref{eq:margin}, whereas a complete dropout ($\gg1$ mag) can passes with probabilities of 97\% and 93\%, respectively.

\begin{deluxetable}{lccccccc}
\tablecaption{Observed break (mag) needed to satisfy Equation \ref{eq:margin} with $B_0=1$, $k=1$. \label{tab:reqbreak}}
\tablehead{\colhead{$\sdrop/\sdet$} & \colhead{S/N 5} & \colhead{6} & \colhead{7} & \colhead{10} & \colhead{15} & \colhead{25} & \colhead{50}}
\startdata
0.7 & 1.56 & 1.45 & 1.37 & 1.25 & 1.16 & 1.09 & 1.04 \\
1.0 & 1.84 & 1.65 & 1.53 & 1.34 & 1.22 & 1.12 & 1.06 \\
1.5 & 2.64 & 2.14 & 1.88 & 1.54 & 1.33 & 1.18 & 1.09 \\
\enddata
\end{deluxetable}

Furthermore, checking detections in the bands bluer than the dropout band helps to refine the sample to LBG candidates.
Instead of the $2\sigma$ non-detection requirement of select-0.2, the production version gives the number of such blue bands, whether all of them are below $2\sigma$, and their weighted mean flux (\texttt{n\_blue}, \texttt{blue\_nd}, and \texttt{blue\_stack\_flux} in Table~\ref{tab:columns}).
Users can easily apply their own condition depending on their science cases (Section~\ref{sec:use}).
On the red side, the production version requires S/N $\ge5$ in the next band redder than the detection band. 
This rejects sources seen in only a single detection band, which were mostly artifacts and moving objects in the pilot run (Section~\ref{sec:site}).
The red band is chosen source by source as the first redder band that covers the candidate.
However, this threshold results in removing all $F129$-dropout candidates in fields with only $F106$, $F129$ and $F158$, such as the HLWAS medium tier.
Therefore, we release the sources without a redder band separately as a reserve sample (\texttt{reserve}~$=1$), with the same columns, scores and cutouts as the candidates.

Pairs of adjacent bands would miss sources whose break falls within a band, as the comparison with \citet{Kokorev2026} shows in Section~\ref{sec:sel02}.
To mitigate this weakness, the production selection adds three pairs that skip one band, namely $F158$ against $F106$, $F184$ against $F129$, and $F213$ against $F158$, and then applies the same selection conditions.
We impose an additional criterion that the dropout band must be below $2\sigma$ for these skip pairs, because a red galaxy with a smooth continuum easily reaches 1 mag across two bands.

\begin{figure}
\epsscale{1.1}
\plotone{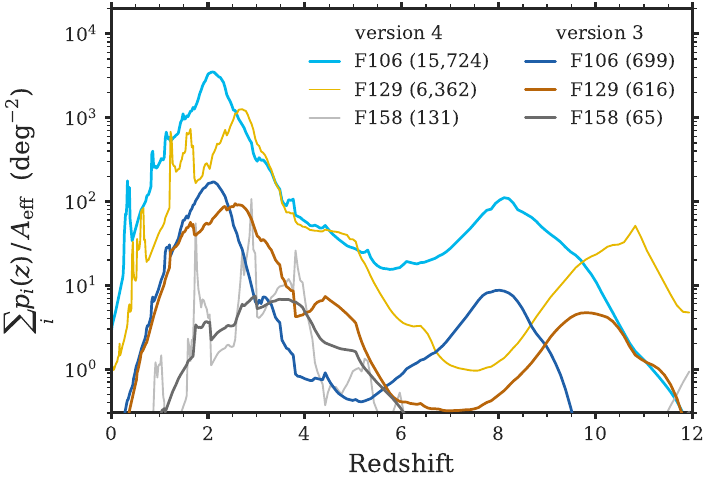}
\caption{Sum of the photo-$z$ probability distributions per unit area of the breaker candidates kept by the classifier in version 4 and of the consensus breakers in version 3, both with the prior (shown on a logarithmic scale for better visibility). 
Symbols are the same as in Fig.~\ref{fig:pz} for version 3, while those of version 4 are drawn in lighter colors for the $F106$ (cyan), $F129$ (yellow), and $F158$ (light gray) dropouts. 
Each distribution is normalized to unity before summing as in Fig.~\ref{fig:pz}. 
\label{fig:pz_v4}}
\end{figure}

In the 12 fields, the updated selection rule yields a total of 31,236 candidates, consisting of 18,815 from adjacent filter pairs and 12,421 from skip filter pairs.
The reserve sample offers a further 14,619 sources, about half of them (7,103) $F184$ dropouts detected in $F213$.
Here, we should note that only 20\% of the reserve sample (2,881) has an artifact score below 0.5 by the updated classifier, against 71\% of the candidates (22,217), in line with the pilot run.
Across the survey areas, PFAC and EDF-S contribute 8,688 and 3,634 candidates, against 877 and 1,051 in the pilot run, and 968 of the 2,931 pilot-run candidates are among them.
The production version now selects the candidate of \citet{Li2026} at $z=8.7$ with a margin of $5\sigma$ in Equation~\ref{eq:margin}.
On the other hand, another high-redshift source, named Roman-EDFS-z10 reported by \citet{Harvey2026}, falls within a bright-star mask and hence is not selected.
With the EAZY set-up of Section~\ref{sec:bright} (no prior), 30\% of the summed $p(z)$ of the 31,236 candidates lies at $z>5$ (Fig.~\ref{fig:pz_v4}).
The fraction becomes 24\% for the 22,217 candidates with an artifact score below 0.5 and 42\% for the 9,373 of these that are undetected in all bluer bands, compared with 35\% for the consensus breakers of the pilot run.
With the magnitude prior of Section~\ref{sec:bright}, the summed $p(z)$ at $z>5$ of the 22,217 candidates amounts to 283~deg$^{-2}$ (6\% of their total of 4,830~deg$^{-2}$), against 25~deg$^{-2}$ (8\% of 330~deg$^{-2}$) for the consensus breakers in the pilot run.

\iffalse
The pilot-run catalog shows what the two new conditions remove.
The red-band requirement alone keeps 1,462 out of 2,931 candidates.
These include 1,261 of the 1,380 consensus breakers but only 136 of the 1,319 consensus artifacts.
Combined with Equation~\ref{eq:margin}, 840 candidates remain (710 breakers and 95 artifacts).
A further 179 candidates satisfy Equation~\ref{eq:margin} but have no redder band, and 159 of them are consensus artifacts.
Of the 670 breakers that are lost, 652 fail Equation~\ref{eq:margin}, and they are faint.
All 69 breakers brighter than 24.5 mag in the detection band are kept, compared with 87\% at 24.5--25.5 mag, 43\% at 25.5--26.0 mag and 18\% at fainter magnitudes.
Most of the lost breakers have observed breaks close to 1 mag and are likely Balmer-break galaxies.
The production catalog is thus weighted toward strong breaks.
The leading candidate RBM-J092325.8$+$265704 passes with a margin of $2.7\sigma$ and S/N $=11$ in $F158$.
This comparison cannot show the sources that the production selection adds, i.e., those from the skip pairs and those removed in the pilot run by the blue-side condition or the artifact cuts.
They are counted in the 31,236 candidates above.
\fi

\begin{deluxetable}{lp{5.0cm}}
\tabletypesize{\scriptsize}
\tablecaption{Columns of the public candidate catalog of the production version. X stands for a band name. \label{tab:columns}}
\tablehead{\colhead{Column} & \colhead{Content}}
\startdata
\texttt{cand\_id} & ID (RBM-Jhhmmss.s$\pm$ddmmss; candidates that share it get a letter, in order of \texttt{Z\_det}) \\
\texttt{skycell} & skycell id \\
\texttt{ra}, \texttt{dec} & position (deg) \\
\texttt{x}, \texttt{y} & pixel position in the skycell \\
\texttt{ellipticity} & $1-b/a$ \\
\texttt{r\_half} & half-light radius (arcsec) \\
\texttt{kron\_radius} & Kron radius \\
\texttt{f04\_X}, \texttt{e04\_X} & flux and error in the $0\farcs4$ aperture (nJy) \\
\texttt{fkron\_X}, \texttt{ekron\_X} & Kron flux and error (nJy) \\
\texttt{nvis\_X} & number of visits covering the source \\
\texttt{mjd\_first\_X}, \texttt{\_last\_X} & first and last observation (MJD) \\
\texttt{det\_band}, \texttt{drop\_band} & detection and dropout bands \\
\texttt{skip\_band}, \texttt{sn\_skip} & skipped band and its S/N \\
\texttt{red\_band}, \texttt{sn\_red} & red band and its S/N, $f_{\rm red}/e_{\rm red}$ \\
\texttt{Z\_det} & $Z_{\rm det}$, S/N in the detection band \\
\texttt{Z\_drop} & $Z_{\rm drop}$, significance of the break (Equation~\ref{eq:margin}) \\
\texttt{Z\_red} & $Z_{\rm red}$, same test against the red band (0.5 mag) \\
\texttt{mag\_det} & detection-band magnitude (AB) \\
\texttt{n\_blue} & number of bands bluer than the dropout band \\
\texttt{blue\_nd} & 1 if all of those bands are below $2\sigma$, 0 otherwise (empty if there is none) \\
\texttt{blue\_stack\_flux}, \texttt{\_err} & weighted mean flux of those bands (nJy) \\
\texttt{dt\_drop\_det} & days between the dropout- and detection-band observations \\
\texttt{score\_art} & classifier score of artifact \\
\texttt{score\_psf} & classifier score of unresolved source \\
\texttt{reserve} & 1 for the reserve sample (no redder band), 0 for a candidate \\
\enddata
\end{deluxetable}

\subsection{Scores and use of the catalog} \label{sec:use}

Each candidate receives two classifier scores, i.e., the probabilities of being an artifact (\texttt{score\_art}) and unresolved (\texttt{score\_psf}).
The artifact score is retrained on the production measurements with all labels collected so far.
The 2,189 labeled sources (843 artifacts and 1,346 breakers) matched to the version 4 catalogs give an out-of-fold AUC of 0.996, with features that do not depend on the filter set of a field.
The unresolved score is trained in each field on numerical stamps of isolated stars and source-free positions, which are stored for every skycell together with those of the candidates.
Here, real stars are added to the empty sky at S/N of 5--300, where single-visit hits are also embedded in part of them to prevent classifiers from misidentifying cosmic rays and hot pixels as point sources.
The score is measured using only the detection band with the highest S/N, through stamp statistics that the catalog holds for every source.
As a result, on simulated stamps not used for training, the AUC is 0.85--0.95 depending on the field and band.
The actual performance is limited by spatial resolution in the detection band, and also detection significance as the AUC falls and also by the detection significance, as the AUC falls to 0.7--0.8 at S/N $<10$.
Because both scores will be revised as labels accumulate, they are kept in a table separate from the catalog and joined to it at each release.

Table~\ref{tab:columns} lists the columns of the public candidate catalog, which includes the number of visits and the times of the first and last observation for every source and band.
These allow sources affected by single-visit events, such as transients and moving objects, to be identified afterwards.
The catalog is deliberately inclusive, and a sample weighted toward Lyman-break galaxies can be drawn from it as follows.
Requiring \texttt{blue\_nd}~$=1$ and \texttt{n\_blue}~$\ge2$ reproduces the blue-side condition of the pilot run.
Where several bluer bands exist, a limit on \texttt{blue\_stack\_flux}/\texttt{blue\_stack\_err} (e.g., $<2$) is better to select LBG candidates is better for selecting LBG candidates because it uses their combined depth.
By applying \texttt{Z\_red}~$>0$, for example, one can keep sources that are not redder than 0.5 mag between the detection and red bands, which removes red galaxies with a Balmer break or dusty star-forming galaxies.
For the skip filter pairs, \texttt{sn\_skip} shows how much flux remains in the skipped band.
The point-source classifier's \texttt{score\_psf} and \texttt{dt\_drop\_det} would help to extract unresolved sources and sources whose dropout may be caused by variability or motion, respectively.
However, raising the threshold on \texttt{Z\_drop} would be less effective for prioritizing LBG candidates.
Among the consensus breakers of EDF-S that remain in the production catalog, the number of sources falls from 349 to 149 between $k=1$ and 2, but the fraction of the summed EAZY $p(z)$ at $z<5$ decreases only from 72\% to 66\%.

\subsection{Weekly operation}

The pipeline usually runs once a week on AWS.
The main target is the HLWAS \citep{Roman2026}, and its medium tier covers $\sim2{,}300$ deg$^2$ in $F106$, $F129$ and $F158$ with two passes of three dithers, and its deep tier consists of two 9.6 deg$^2$ fields observed in seven filters.
Restricted to the three medium-tier bands, the classifier retains its performance for $F129$-detected sources (AUC $=0.999$) but is weaker for $F158$-detected sources without a redder band (AUC $=0.982$; Table~\ref{tab:clf}).
A scheduled job identifies skycells in the public bucket that are new or have received new visits, stacks the visits, detects and measures sources, and applies the selection of Section~\ref{sec:sel03}, all with fixed scripts on the server.
New candidates are scored and registered on the website platform. 
Moreover, we plan to implement a language model that reads a summary of the run together with the cutouts and writes a short report so that we can quickly check anomalies such as unusual numbers of candidates or failed skycells.
Breaker candidates are made public after this review, by hand during the first weeks of operation, after which the most processes will be automated after which most of the process will be automated.

On the classify page, the community labels on the website are narrowed to artifact, breaker and can't tell in the production version, where the single-band label is dropped because the red-band requirement removes such sources.
The two classifier scores are shown after the vote, and the unresolved score from \texttt{score\_psf} takes the place of a QSO or star label.
There is no Lyman/Balmer label here, since users could not separate the two just by eye (Section~\ref{sec:site}), and the EAZY photometric redshift is shown instead.
The production candidates are too many to classify at once, especially with a small research community.
Thus, classification is limited at first to the 11,787 candidates of PFAC and EDF-S that were not labelled in the pilot run that were not labeled in the pilot run, starting with the 4,464 that are undetected in all bluer bands (\texttt{blue\_nd}~$=1$), for which the removal of artifacts matters most.
The reserve sample is listed and can be downloaded separately on the catalog page, and is not in the classification queue.
A candidate that coincides with a pilot-run candidate keeps its votes, and the votes of the pilot run are archived on Zenodo (version 3).
A weekly report page lists the fields processed, the numbers of new candidates, and the candidates reported in the literature.

%% ====================================================================================================
\section{Summary} \label{sec:summary}

We have built the Roman Breaker Monitor, an open web platform that selects breaker candidates from Roman Level 3 mosaics, where ORCID-authenticated researchers can label them based on the cutout previews of available filters, and the labels are used to improve a classifier (real objects versus artifacts). 
After the first week of its pilot operation based on the commissioning data released on 2026 December 9, our initial results are summarized as follows.

\begin{enumerate}
\item We stacked the per-visit L3 mosaics of 1,215 skycells from five programs, which cover 5.2 deg$^2$, or 4.2 deg$^2$ in the effective area, to $5\sigma$ depths of 25.3--27.2 mag in the $F106$, $F129$ and $F158$ bands (Section~\ref{sec:data}).
\item The pilot-run selection obtained 2,931 breaker candidates detected in $F129$ or redder bands with a break (Section~\ref{sec:pipeline}).
\item During the first one-week trial period, users cast 7,457 votes, and every candidate received at least two. 
A consensus (with $\ge2$ votes) was reached for 1,380 candidates as breakers and for 1,319 as artifacts. 
The artifact fraction decreases from 72\% at S/N $=5$--6 to 30\% at S/N $>10$, and sharp spots and spikes account for most artifacts. 
Practically, the collected labels help to separate real sources from artifacts (Section~\ref{sec:site}).
\item Among the columns in the L4 catalogs, \texttt{psf\_gof} $>3$ or \texttt{ellipticity} $>0.7$ can flag 59.4\% of the cross-matched artifacts against 2.1\% of the consensus breakers (Section~\ref{sec:l4}).
\item A gradient-boosted classifier using only L3 photometry and stamp statistics successfully separates artifacts from real objects with AUC $=0.997$, removing 98.5\% of the artifacts at a 5\% loss of real sources. 
When restricted to the three medium-tier bands ($F106$, $F129$ and $F158$), the AUC is 0.999 for $F129$-detected and 0.982 for $F158$-detected sources (Section~\ref{sec:classifier}).
\item After artifact removal, we obtained 1,466 candidates. 
Four representative bright $F106$ dropouts have photo-$z$ solutions at $z=7.7$--8.6, with secondary solutions at $z=1.6$--1.9 (Section~\ref{sec:bright}).
\item In the production version, we adopt one selection rule for all depths for the HLWAS survey data (medium and deep tiers), which requires the break to exceed 1 mag at $1\sigma$ and a detection in a second red band. 
Breaker candidates without a redder band are released as a reserve sample. 
The selection process will be automated and updated weekly on AWS (Section~\ref{sec:production}).
\end{enumerate}

To roughly estimate the expected number counts of the HLWAS medium tier after artifact removal, we adopted the nine CAR-168 fields (usable area 3.10 deg$^2$) as a reference. 
One should note that eight of them have one visit of 790--900 s per band and one (142p27) has 1,620 s, whereas the medium tier has about 535 s per filter. 
Starting from the version 4 candidates with an artifact score below 0.5, we multiplied all flux errors by $\sqrt{t_\mathrm{exp}/535\,{\rm s}}=1.22$--1.32 (1.80 for 142p27; median per field, with $t_\mathrm{exp}$ the exposure time of the skycell), corresponding to 0.2--0.3 mag (0.6 mag) shallower data, and reapplied the target selection with the $F106$, $F129$ and $F158$ bands alone. 
Under the production rule (Equation~\ref{eq:margin}), 2,924 objects remain as candidates, or 942 deg$^{-2}$ (600--1,390 deg$^{-2}$ from field to field). 
Assuming an effective area fraction of 85\%, we expect $\sim1.8\times10^6$ $F106$ dropouts with a second red band over $\sim2{,}300$ deg$^2$. 
We here note that $F129$ dropouts detected only in $F158$ are not included in this number and belong to the reserve sample. 

The catalog described in this paper, including the vote counts and the classifier scores, is available on Zenodo \citep[version 3;][]{Shimakawa2026}, and the latest candidates and labels are available at \url{https://romanbreakers.org}.
We should note that the current results rely on human labels as the truth, include no spectroscopic confirmation, and are based on commissioning data whose properties may differ from those of the survey data. 
The next steps are the weekly operation on the HLWAS data from 2027 January, the revision of the two classifiers as labels accumulate, and a measurement of the contamination by low-redshift galaxies in three-band data.
The production catalog of the commissioning fields will be archived as version 4 under the same DOI.

%% Please use the acknowledgment and contribution environments. This will be anonomyized when the "anonymous" style option is used. 
\begin{acknowledgments}
%We thank the anonymous referee for useful comments.
We thank the users of the Roman Breaker Monitor who classified candidates, in particular contributors with $\ge 100$ classifications (appearing on the website\footnote{\url{https://romanbreakers.org/acknowledgments/}} if they approve it).
This work is financially supported by Waseda University Grant for Special Research Projects 2026C-667 (RS) and MEXT/JSPS KAKENHI Grant Numbers JP25K01044 (RS), JP25K01032 (RS), JP25K24918 (TM), JP25K01043 (KI), JP26H02069 (RS, MO, KI, and AKI), and JP26K07155 (MO).
GCJ acknowledges support by the Science and Technology Facilities Council (STFC), by the ERC through Advanced Grant 695671 ``QUENCH'', and by the UKRI Frontier Research grant RISEandFALL.
KI acknowledges support from the JST FOREST Program (JPMJFR2466).

This work is based on observations made with the NASA Nancy Grace Roman Space Telescope. 
Roman is supported by NASA's Science Mission Directorate. 
The data were obtained from the Mikulski Archive for Space Telescopes at the Space Telescope Science Institute, which is operated by the Association of Universities for Research in Astronomy, Inc., under NASA contract NAS5-26555 for Roman. 
These are associated with the commissioning observations PID 1020, 1028, 1061, 1062, 1084, 1088 and 1089, and were read from the public bucket \texttt{s3://stpubdata/roman/public/} on Amazon Web Services. 
All the Roman data used in this paper can be found in MAST: \dataset[doi:10.17909/bj09-b527]{https://doi.org/10.17909/bj09-b527}.

The check against known spec-$z$ sources used the DAWN JWST Archive (DJA; \citealt{Brammer2025}) compilation of public JWST/NIRSpec spectra (v4.4); DJA is an initiative of the Cosmic Dawn Center, which is funded by the Danish National Research Foundation under grant DNRF140. 
It also used the DeepDive data release \citep{Ito2026,Ito2026cat}. 
The website uses the SIMBAD database \citep{Wenger2000} and the Aladin sky atlas \citep{Bonnarel2000}, including Aladin Lite \citep{Boch2014,Baumann2022}, operated and developed at the Centre de Donn\'ees astronomiques de Strasbourg (CDS), France \citep{Genova2000}.
Sign-in uses the ORCID public API. 

The authors used large language models (Claude, Anthropic) to assist with code development and with the language editing of the manuscript. 
All outputs were reviewed and verified by the authors, who take full responsibility for the content of this paper.
The pipeline in the production version will also use Claude for a weekly review of the run (Section \ref{sec:production}).

This work has made use of data from the European Space Agency (ESA) mission {\it Gaia} (\url{https://www.cosmos.esa.int/gaia}), processed by the {\it Gaia} Data Processing and Analysis Consortium (DPAC, \url{https://www.cosmos.esa.int/web/gaia/dpac/consortium}). Funding for the DPAC has been provided by national institutions, in particular the institutions participating in the {\it Gaia} Multilateral Agreement.

The sky viewer on the website displays images of the DESI Legacy Imaging Surveys \citep{Dey2019}, HSC-SSP \citep{Aihara2019}, Pan-STARRS1 \citep{Chambers2016}, and unWISE \citep{Lang2014}, served by CDS in the HiPS format. 
These images are not used in the analysis of this paper, and the acknowledgments requested by these surveys are given on the website (\url{https://romanbreakers.org/acknowledgments/}).
\end{acknowledgments}

\begin{contribution}
%%This section gives authors the space to recognize author contributions. The text inside this environment is NOT counted towards the total word quanta. At a minimum, manuscripts are expected to include this text:

RS was responsible for writing and submitting the manuscript.
All authors completed 100 or more classifications and contributed to the construction of the classifier used in this work.

%% But authors are expected to provide more specific details, e.g. 
%%
%%SC was responsible for writing and submitting the manuscript.
%%WWM came up with the initial research concept and edited the manuscript.
%%OTS obtained the funding and edited the manuscript.
%%EBF provided the formal analysis and validation. He also edited the manuscript.
%%GEH Supervised the undergraduates, wrote the software and administers the project github and Zenodo repositories.
%%
%% Authors can use the Contributor Role Taxonomy (CRediT) at
%% for ideas on how write a good statement tailored to their needs.

\end{contribution}

\facility{Roman (WFI)}

\software{NumPy \citep{Harris2020},
          SciPy \citep{Virtanen2020},
          ASDF (+ LZ4) \citep{Greenfield2015,Greenfield2022},  
          matplotlib \citep{Hunter2007},
          pandas \citep{Team2022},
          Scikit-learn \citep{Pedregosa2011},
          astropy \citep{AstropyCollaboration2022},
          EAZY \citep{Brammer2008,Brammer2021},
          Photutils \citep{Bradley2026}
          }


% \appendix

%% For this sample we use BibTeX plus aasjournalv7.bst to generate the

\bibliography{refs}{}
\bibliographystyle{aasjournalv7.1}



\end{document}